\documentclass{article}
\usepackage{spconf,amsmath,amssymb,graphicx,booktabs,xcolor}
\usepackage[hidelinks,pdfusetitle]{hyperref}
\newcommand{\method}{AG-SMKL}

\title{Multiscale Graph-Spectral Kernel Learning for Small-Sample Multimodal Alzheimer's Disease Classification}

\name{Aidan Chen$^{1}$, Chee-Ming Ting$^{1}$, Junn Yong Loo$^{2}$, Fuad Noman$^{1}$\sthanks{Corresponding author: Fuad Noman, Fuad.Noman@monash.edu}}
\address{
$^{1}$School of Information Technology, Monash University Malaysia\\
$^{2}$School of Electrical and Electronic Engineering, Nanyang Technological University
}
\begin{document}
\ninept   % 9 pt, permitted by spconf; needed to fit 4 pages of content
\maketitle

\begin{abstract}
Gray-matter (GM) and fractional-anisotropy (FA) MRI provide complementary structural information for Alzheimer's disease (AD) classification, yet identifying informative anatomical scales and cross-modal interactions remains challenging in small cohorts. Existing multimodal, graph-based, and Bayesian approaches address multiscale representation, anatomical structure, and relevance learning largely separately. We propose \method, an Atlas-Graph Spectral Multiple Kernel Learning framework that represents regional GM and FA on a shared atlas graph, decomposes them into raw, smooth, and residual signals at multiple heat-diffusion scales, constructs unimodal and scale-matched cross-modal kernels, and learns their relevance through Gaussian-process evidence using the full training fold. On OASIS-3 ($N=244$), \method\ achieves 82.4\% accuracy and 0.891 AUC, the highest mean performance on both metrics among the evaluated methods. Ablations show that evidence-based kernel weighting improves accuracy by approximately 5.7 percentage points over uniform kernel averaging, while the learned relevances consistently concentrate on the coarsest-scale GM residual, highlighting the importance of suppressing broad subject-level variation.
\end{abstract}


% ---------------------------------------------------------------------------
\section{Introduction}
\label{sec:intro}
Multimodal MRI provides complementary views of Alzheimer's disease (AD)-related brain structure. Structural MRI (sMRI) captures macroscopic gray-matter atrophy, whereas diffusion MRI, commonly characterized using diffusion tensor imaging (DTI) measures such as fractional anisotropy (FA), provides information on white-matter microstructure and connectivity~\cite{zhu2021dual,nie2024surface}. Motivated by this complementarity, multimodal studies have combined sMRI and DTI for AD-related prediction~\cite{massalimova2021input,cai2023graph}. However, limited sample size and high dimensionality remain major challenges for deep learning in AD neuroimaging, increasing the risk of overfitting and poor generalization~\cite{ma2026predicting}. Conventional classifiers applied directly to vectorized regional measurements, on the other hand, do not explicitly model anatomical relationships among atlas regions or decompose regional variation into graph-spectral components. This motivates a data-efficient representation that preserves anatomical organization while exposing scale-specific unimodal and cross-modal information.

Recent work addresses complementary aspects of multimodal neuroimaging analysis. Deep fusion methods learn cross-modal interactions through multiscale or attention-based architectures; for example, MMTFN combines multiscale representations with Transformer-based MRI--PET fusion~\cite{miao2024mmtfn}, while DiaMond uses self- and bi-attention to integrate MRI and PET features~\cite{li2025diamond}. 
Such models learn modality interactions implicitly within end-to-end networks rather than exposing a compact set of anatomically defined, scale-specific representations. Brain-graph methods instead exploit inter-regional relationships through anatomical and functional connectomes~\cite{chan2024subtype,li2026ddgat}, but operate primarily on connectivity graphs rather than regional GM and FA signals represented on a common atlas graph. Graph signal processing (GSP) explicitly separates signals according to their spectral content on an underlying graph~\cite{preti2023gsp}, whereas Bayesian approaches such as BALDUR provide relevance learning for high-dimensional multimodal data in small-sample settings~\cite{belenguer2025baldur}. Recent alternatives also include parameter-efficient tabular models~\cite{gorishniy2025tabm}, tabular foundation models~\cite{grinsztajn2025tabpfn25,grinsztajn2026tabpfn3}, and pretrained 3D medical-image representations~\cite{wald2024openmind,zhao2026udip}, which provide strong data-driven baselines but do not explicitly model atlas-graph spectral structure. However, these approaches do not jointly provide multiscale graph-spectral decomposition of aligned GM and FA signals, explicit modality-specific and cross-modal candidates, and data-efficient relevance learning for selecting among them.

To address these gaps, we propose \method, an Atlas-Graph Spectral Multiple Kernel Learning framework that unifies multiscale graph-spectral representation, explicit cross-modal similarity modeling, and evidence-based relevance learning for small-sample multimodal AD classification. Our contributions are threefold: (1) a shared-atlas multiscale graph representation of regional GM and FA, from which raw, smooth, and residual kernels are constructed together with scale-matched GM--FA product kernels; 
% (1) a shared-atlas multiscale decomposition of GM and FA into raw, smooth, residual, and scale-matched cross-modal kernels;
(2) evidence-based learning of relative kernel relevance using the full training fold, avoiding a separate validation split for kernel selection; and (3) an interpretable relevance-analysis framework that quantifies the contributions of modality, graph-spectral scale, and cross-modal interaction to the final prediction.

% ---------------------------------------------------------------------------
\begin{figure*}[!ht]
\centering
    \includegraphics[width=\linewidth]{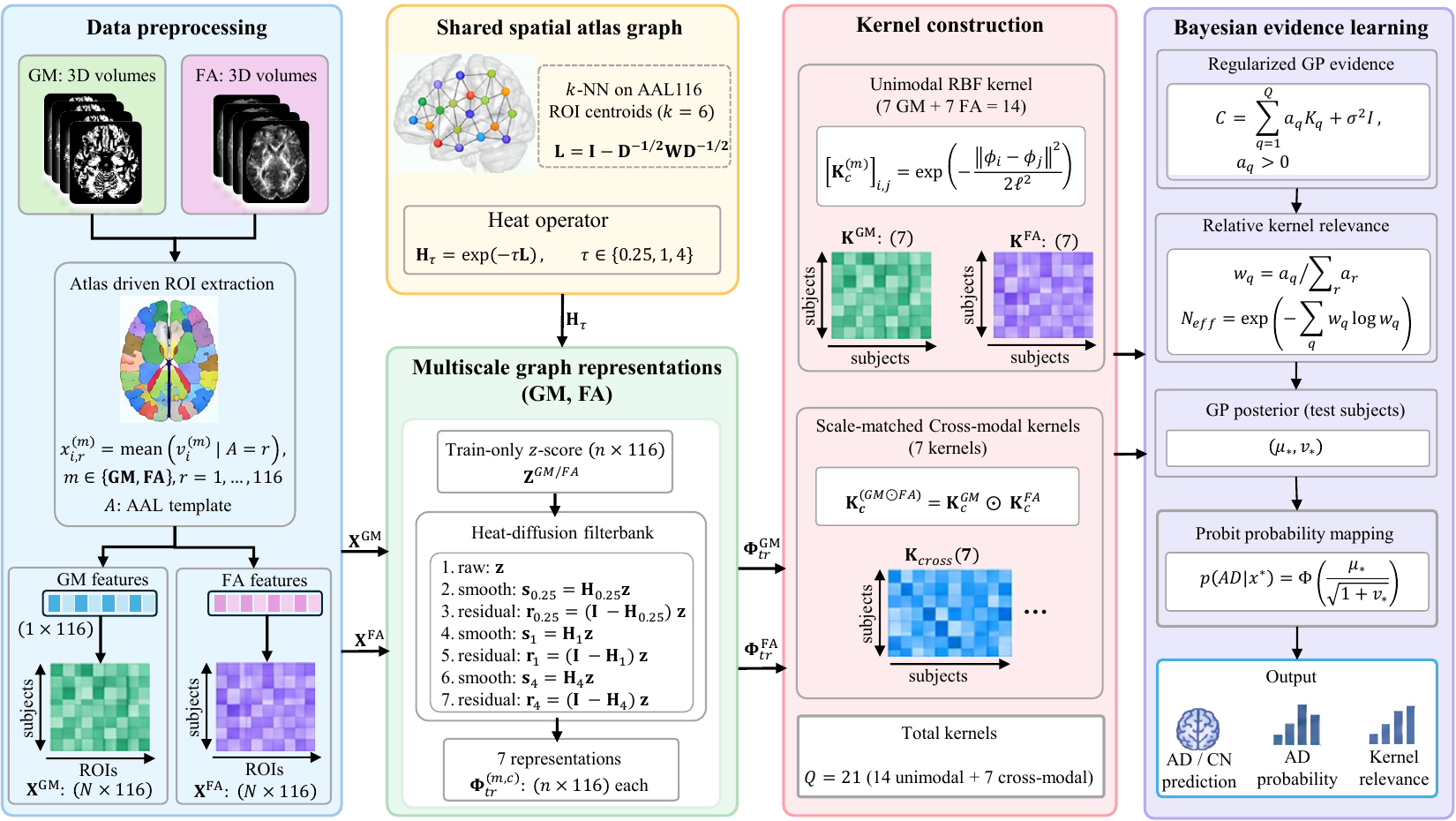}
    \vspace{-5mm}
    \caption{Overview of \method. AAL116 GM and FA regional signals are
    standardized using outer-training statistics and processed on a shared
    spatial atlas graph by a heat-diffusion filterbank at
    $\tau\in\{0.25,1,4\}$, yielding raw, smooth, and residual
    representations. These generate 14 unimodal and seven scale-matched
    GM$\odot$FA product kernels ($Q=21$). Kernel amplitudes and noise are
    estimated by regularized GP evidence on the full outer-training fold;
    normalized amplitudes provide relative kernel relevance, while the GP
    posterior is mapped to an AD probability.}
    \label{fig:pipeline}
\vspace{-3mm}
\end{figure*}

\section{Methods}
\label{sec:method}

% Fig.~\ref{fig:pipeline} illustrates the overall \method\ framework. 
% For each subject, regional GM and FA measurements are represented as signals on a shared spatial atlas graph. 
% A multiscale heat-diffusion filterbank generates raw, smooth, and residual graph representations, from which modality-specific and scale-matched cross-modal similarity kernels are constructed. 
% Gaussian-process evidence learns the relative relevance of these kernels from the full outer-training fold, and the resulting kernel combination yields a probabilistic AD prediction together with interpretable kernel relevances.
Fig.~\ref{fig:pipeline} illustrates \method. Regional GM and FA features are represented on a shared atlas graph, decomposed into multiscale graph-spectral signals, converted to unimodal and cross-modal kernels, and combined using Gaussian-process evidence learning.

\subsection{Shared Atlas Graph and Regional Signals}

For subject $i$ and modality $m\in\{\mathrm{GM},\mathrm{FA}\}$, let $\mathbf{x}^{(m)}_i\in\mathbb{R}^{R}$ denote the regional feature vector, with $R=116$ AAL116 regions~\cite{tzourio2002aal}. Each entry is the mean GM or FA map value within one atlas region. The same ascending non-zero AAL label order is used for both modalities and the graph nodes, ensuring one-to-one correspondence between regional features and graph vertices. GM and FA features are standardized separately using outer-training statistics only, which are then applied to the corresponding test subjects; the resulting standardized regional vector is denoted by $\mathbf{z}^{(m)}_i\in\mathbb{R}^{R}$.

We construct a shared spatial atlas graph from AAL116 geometry, independently of subject data and diagnosis labels. Let $\mathbf{c}_r\in\mathbb{R}^{3}$ be the centroid of region $r$ and $d_{rs}=\|\mathbf{c}_r-\mathbf{c}_s\|_2$. Each region is connected to its $k=6$ nearest neighbors, with
$\widetilde W_{rs}=\exp(-d_{rs}^2/2\bar d^{\,2})$ for selected neighbors and zero otherwise, where $\bar d$ is the median inter-centroid distance. The adjacency is symmetrized as $\mathbf{W}=\max(\widetilde{\mathbf W},\widetilde{\mathbf W}^{\top})$. With $\mathbf{D}=\operatorname{diag}(\mathbf{W}\mathbf{1})$, the normalized Laplacian $\mathbf{L}=\mathbf{I}-\mathbf{D}^{-1/2}\mathbf{W}\mathbf{D}^{-1/2}=\mathbf{U}\boldsymbol{\Lambda}\mathbf{U}^{\top}$ defines the graph Fourier basis, with increasing eigenvalues corresponding to progressively less smooth spatial patterns~\cite{shuman2013gsp}.

\subsection{Multiscale Graph-Spectral Representations}

Using the normalized Laplacian $\mathbf{L}$, we define the heat-diffusion operator
$\mathbf{H}_{\tau}=\exp(-\tau\mathbf{L})
=\mathbf{U}\exp(-\tau\boldsymbol{\Lambda})\mathbf{U}^{\top}$,
whose spectral response $\exp(-\tau\lambda)$ increasingly attenuates
higher graph frequencies as $\tau$ grows. For each
$\tau\in\mathcal{S}=\{0.25,1,4\}$ and modality $m$, the standardized
regional signal is decomposed into a smooth component
$\mathbf{s}^{(m,\tau)}_i=\mathbf{H}_{\tau}\mathbf{z}^{(m)}_i$
and its complementary residual
$\mathbf{r}^{(m,\tau)}_i=(\mathbf{I}-\mathbf{H}_{\tau})
\mathbf{z}^{(m)}_i$.
Together with the raw standardized signal $\mathbf{z}^{(m)}_i$, this
produces seven representations per modality. We index these representations by
$c\in\mathcal{C}=\{\mathrm{raw},s_{0.25},r_{0.25},s_1,r_1,s_4,r_4\}$
and denote the corresponding subject-level vector by
$\boldsymbol{\phi}^{(m,c)}_i$.
Stacking the outer-training subjects gives
$\boldsymbol{\Phi}^{(m,c)}_{\mathrm{tr}}\in\mathbb{R}^{n\times R}$.

\subsection{Unimodal and Scale-Matched Cross-Modal Kernels}

For each modality $m$ and representation $c$, we construct an RBF kernel
$[\mathbf{K}^{(m)}_{c}]_{ij}
=\exp(-\|\boldsymbol{\phi}^{(m,c)}_i-\boldsymbol{\phi}^{(m,c)}_j\|_2^2/(2\ell_{m,c}^2))$,
where $\ell_{m,c}^2$ is the median squared distance between outer-training subjects. The same bandwidth is used when computing similarities to test subjects. The seven representations per modality therefore yield 14 unimodal kernels. To model cross-modal similarity while preserving representation and scale
correspondence, we additionally form
$\mathbf{K}^{(\mathrm{GM}\odot\mathrm{FA})}_{c}
=
\mathbf{K}^{(\mathrm{GM})}_{c}
\odot
\mathbf{K}^{(\mathrm{FA})}_{c}$,
where $\odot$ denotes the Hadamard product. Thus, two subjects receive
high cross-modal similarity only when they are similar in both GM and FA
under the same representation $c$. By the Schur product theorem, each
product kernel remains positive semidefinite. Pairing only matched raw,
smooth, and residual representations at the same diffusion scale gives
seven cross-modal kernels, for a total of
$Q=14+7=21$ candidate kernels, denoted
$\{\mathbf{K}_q\}_{q=1}^{Q}$.

\subsection{Evidence-Based Kernel Relevance and Prediction}

For the $n$ training subjects, let $y_i\in\{0,1\}$ denote the diagnosis
(CN/AD) and define signed labels $\tilde y_i=2y_i-1$, their training mean
$\bar{\tilde y}=n^{-1}\sum_i\tilde y_i$, and centered targets
$t_i=\tilde y_i-\bar{\tilde y}$. We model
$\mathbf{t}=\mathbf{f}+\boldsymbol{\varepsilon}$ with
$\mathbf{f}\sim\mathcal{N}(\mathbf{0},\sum_{q=1}^{Q}a_q\mathbf{K}_q)$,
$a_q>0$, and
$\boldsymbol{\varepsilon}\sim\mathcal{N}(\mathbf{0},\sigma^2\mathbf{I})$,
giving an exact Gaussian-likelihood GP score model~\cite{rasmussen2006gpml}.

Let $\theta_q=\log a_q$ and $\rho=\log \sigma^2$, with $\boldsymbol{\theta}=\left[\theta_1, \ldots, \theta_Q\right]^{\top}$.
Up to an additive constant, the regularized log evidence is
\begin{equation}
\begin{aligned}
\mathcal{J}={}&
-\tfrac12\mathbf{t}^{\top}\mathbf{C}^{-1}\mathbf{t}
-\tfrac12\log|\mathbf{C}| \\
&-\tfrac{\lambda}{2}
\left(
\|\boldsymbol{\theta}-\theta_0\mathbf{1}\|_2^2
+(\rho-\rho_0)^2
\right),
\end{aligned}
\label{eq:evidence}
\end{equation}
where $\mathbf{C}=\sum_{q=1}^{Q}e^{\theta_q}\mathbf{K}_q
+e^{\rho}\mathbf{I}$, $\theta_0=\log(1/Q)$,
$\rho_0=\log 0.25$, and $\lambda=0.02$.

The first two terms balance data fit and covariance complexity, while the
last term corresponds to weak Gaussian priors on the log hyperparameters.
Bounded L-BFGS-B is initialized at the prior centers, with a $10^{-8}$
jitter added to $\mathbf{C}$ for numerical stability. All $Q+1=22$
learned hyperparameters are estimated from the full outer-training fold,
without a separate validation subset.

For interpretation, the fitted amplitudes are normalized as
$w_q=a_q/\sum_j a_j$, and their concentration is summarized by
$N_{\mathrm{eff}}=\exp(-\sum_q w_q\log w_q)$.
Prediction uses the fitted amplitudes $a_q$ directly; $w_q$ therefore
measures relative relevance within the fixed kernel set.

For a test subject, let
$\mathbf{k}_*=\sum_q a_q\mathbf{k}_{q,*}$ and
$\boldsymbol{\alpha}=\mathbf{C}^{-1}\mathbf{t}$.
The latent predictive mean and variance are
$\mu_*=\bar{\tilde y}+\mathbf{k}_*^\top\boldsymbol{\alpha}$ and
$v_*=k_{**}-\mathbf{k}_*^\top\mathbf{C}^{-1}\mathbf{k}_*$,
where $k_{**}=\sum_q a_q$ since all candidate kernels have unit
self-similarity. We apply a post-hoc probit mapping to the latent score,
$p(\mathrm{AD}\mid\mathbf{x}_*)=
\Phi(\mu_*/\sqrt{1+v_*})$; hence a $0.5$ threshold is equivalent to
$\mu_*\geq0$.

% ---------------------------------------------------------------------------

\begin{table}[t]
\centering
\caption{Results on OASIS-3 ($N=244$), mean\,$\pm$\,SD over the five outer folds (\%).}
\label{tab:main}
\small
\setlength{\tabcolsep}{5pt}
\begin{tabular}{@{}lcc@{}}
\toprule
Method & ACC & AUC \\
\midrule
\multicolumn{3}{@{}l}{\emph{Regional features (116 GM + 116 FA)}}\\
L2-LR (tuned $C$)              & 80.3$\pm$4.1 & 87.4$\pm$3.3 \\
Elastic-net LR                 & 79.9$\pm$5.4 & 87.4$\pm$1.9 \\
RBF-SVM                        & 76.6$\pm$4.7 & 85.9$\pm$4.2 \\
CatBoost                       & 75.8$\pm$2.6 & 86.0$\pm$2.2 \\
TabM                           & 73.4$\pm$5.7 & 86.0$\pm$2.9 \\
TabPFN-2.5                     & 77.9$\pm$7.4 & 87.3$\pm$3.4 \\
TabPFN-3                       & 78.7$\pm$4.5 & 87.0$\pm$2.5 \\
MLP, GM--FA fusion             & 74.2$\pm$4.9 & 81.3$\pm$4.4 \\
\midrule
\multicolumn{3}{@{}l}{\emph{Image-based / pretrained}}\\
3D SSL encoder, fine-tuned     & 79.1$\pm$3.9 & 85.7$\pm$2.3 \\
3D SSL encoder, frozen         & 76.6$\pm$4.5 & 81.5$\pm$3.4 \\
GM + UDIP FA embedding, LR     & 78.3$\pm$3.9 & 86.7$\pm$2.2 \\
MK-SVM (GM, JHU-FA, UDIP)      & 77.5$\pm$0.2 & 84.9$\pm$1.8 \\
\midrule
\textbf{\method\ (ours)}       & \textbf{82.4$\pm$2.4} & \textbf{89.1$\pm$1.2} \\
\bottomrule
\end{tabular}
\end{table}

\section{Experimental Results}
\label{sec:results}
\subsection{Experimental Setup}

\noindent\textbf{Data and protocol.}
We evaluated \method\ on $N=244$ OASIS-3 participants~\cite{lamontagne2019oasis3},
comprising 120 AD and 124 cognitively normal (CN) subjects with T1w and
diffusion MRI from the same retained session. CN subjects had only
cognitively normal clinical visits, whereas AD subjects had an AD-dementia
diagnosis at one or more visits; uncertain and non-AD dementia cases were
excluded. The cohort was formed after 1:1 propensity-score matching on age,
sex, and education, followed by exclusion of subjects lacking the required
derived maps. T1w scans were normalized to MNI152NLin2009cAsym at 2\,mm and segmented
to obtain GM probability maps using fMRIPrep 23.2.0~\cite{esteban2019fmriprep}.
Diffusion MRI was processed with QSIPrep 0.24.0~\cite{cieslak2021qsiprep};
tensor FA was reconstructed with DSI Studio and resampled to the same MNI
grid. GM and FA were summarized over the common AAL116 atlas as described
in Sec.~2.1. All methods used the same stratified five-fold outer split, with every
data-dependent operation, including feature standardization, kernel
bandwidth estimation, relevance learning, and baseline tuning, restricted
to the corresponding outer-training fold. The design parameters of
\method\ ($k=6$, $\mathcal{S}=\{0.25,1,4\}$, and the evidence prior) were fixed across all folds and were not tuned within the outer-testing CV folds. Hyperparameters of conventional trainable baselines were
selected within the outer-training data, while methods requiring early
stopping used an internal 20\% validation subset. We report ACC and AUC as
mean$\pm$SD over the five outer folds; paired differences between
\method\ and the strongest comparator are evaluated from pooled
out-of-fold predictions using exact McNemar and DeLong tests~\cite{delong1988auc}.

\noindent\textbf{Comparison methods and ablations.}
Regional-feature baselines include L2 and elastic-net logistic regression,
RBF-SVM, CatBoost, TabM~\cite{gorishniy2025tabm},
TabPFN-2.5~\cite{grinsztajn2025tabpfn25},
TabPFN-3~\cite{grinsztajn2026tabpfn3}, and an MLP with GM--FA
interaction fusion. Image/pretrained comparisons include an
OpenMind-pretrained 3D SSL encoder~\cite{wald2024openmind} evaluated with
fine-tuning or frozen features, GM combined with the pretrained UDIP FA
representation~\cite{zhao2026udip}, and an MK-SVM using GM, JHU-FA, and
UDIP kernels. Ablations first compare GM and FA inputs using tuned L2-LR and
evaluate successive \method\ components; in the uniform-kernel ablation,
the same 21 kernels are averaged equally while a global kernel amplitude
and noise variance are fitted using the same evidence objective.

\subsection{Comparison with Baselines}
Among the comparison methods in Table~\ref{tab:main}, tuned L2-LR provided
the strongest overall benchmark, achieving $80.3\pm4.1\%$ ACC and
$87.4\pm3.3\%$ AUC. \method\ achieved $82.4\pm2.4\%$ ACC and
$89.1\pm1.2\%$ AUC, giving the highest mean performance on both metrics
among all evaluated methods. In contrast, the nonlinear regional-feature,
tabular, and image/pretrained baselines did not exceed the tuned L2-LR on
both metrics, highlighting the competitiveness of compact regional
representations in this small-sample setting. 

To assess whether the improvement over the strongest comparator was
supported at the subject level, we compared the pooled out-of-fold
predictions of \method\ and L2-LR. \method\ corrected 13 errors made by
L2-LR while introducing 8 new errors; the difference in classification
was not statistically significant (exact McNemar $p=0.38$). The pooled
AUC increased by $0.014$, but this difference was also not significant
(DeLong $p=0.14$). Because out-of-fold models have overlapping training folds, these tests are supportive rather than independent confirmatory evidence. %Thus, the results support higher mean performance of \method\ under the present five-fold protocol, but do not establish statistical superiority over L2-LR on this cohort. These comparisons are restricted to a single OASIS-3 cohort; independent and acquisition-aware validation is therefore required to determine the generalizability of the observed performance differences.
Thus, \method\ shows higher mean performance under five-fold CV, but not statistical superiority over L2-LR. Evaluation is limited to one OASIS-3 cohort, requiring independent acquisition-aware validation to assess generalizability.

\begin{table}[t]
\centering
\caption{Modality comparison and \method\ ablations on OASIS-3, 
mean\,$\pm$\,SD over five outer folds (\%). 
The modality comparison uses tuned L2-LR on the same folds; 
GM\,+\,FA corresponds to the L2-LR result in Table~\ref{tab:main}. 
$Q$ denotes the number of kernels and is not applicable to L2-LR.}
\label{tab:ablation}
% \small
\setlength{\tabcolsep}{5pt}
\begin{tabular}{@{}lccc@{}}
\toprule
Variant & $Q$ & ACC & AUC \\
\midrule
\multicolumn{4}{@{}l}{\emph{Modality comparison (tuned L2-LR)}}\\
FA only
    & -- & 63.9$\pm$5.4 & 68.5$\pm$5.8 \\
GM only
    & -- & 78.3$\pm$6.5 & 84.8$\pm$4.8 \\
GM + FA
    & -- & \textbf{80.3$\pm$4.1} & \textbf{87.4$\pm$3.3} \\
\midrule
\multicolumn{4}{@{}l}{\emph{\method\ construction}}\\
GP, raw GM + FA kernels
    & 2 & 79.5$\pm$3.2 & 89.1$\pm$2.2 \\
\quad + smooth/residual kernels
    & 14 & 81.6$\pm$3.2 & 88.8$\pm$1.5 \\
\quad + GM$\odot$FA kernels (\method)
    & 21 & \textbf{82.4$\pm$2.4} & \textbf{89.1$\pm$1.2} \\
Uniform kernel average
    & 21 & 76.6$\pm$3.2 & 87.5$\pm$2.3\\
\bottomrule
\end{tabular}
\end{table}

\subsection{Modality and Component Ablations}

Table~\ref{tab:ablation} first compares the input modalities using the
same tuned L2-LR. GM alone achieves $78.3\pm6.5\%$ ACC and
$84.8\pm4.8\%$ AUC, substantially above FA alone
($63.9\pm5.4\%$ and $68.5\pm5.8\%$, respectively). Combining GM and FA
increases performance to $80.3\pm4.1\%$ ACC and $87.4\pm3.3\%$ AUC,
corresponding to gains of 2.0 and 2.6 percentage points over GM alone.
This is consistent with FA providing complementary information when
combined with the stronger GM representation, despite its weaker
standalone performance. Since this comparison uses L2-LR, it supports the
multimodal input choice but does not by itself quantify the contribution
of \method's cross-modal kernels.

Within \method, the raw GM+FA two-kernel GP achieves
$79.5\pm3.2\%$ ACC and $89.1\pm2.2\%$ AUC. Adding the 12 smooth and
residual unimodal kernels raises ACC by 2.1 points to
$81.6\pm3.2\%$, while AUC remains similar at $88.8\pm1.5\%$.
Adding the seven scale-matched GM$\odot$FA product kernels yields the full
model, further increasing ACC to $82.4\pm2.4\%$ and returning AUC to
$89.1\pm1.2\%$. Thus, the graph-spectral and cross-modal extensions
primarily improve fixed-threshold classification accuracy rather than
progressively increasing AUC. The largest ablation effect occurs when
evidence-based relative weighting is removed: uniformly averaging the
same 21 kernels reduces ACC to $76.6\pm3.2\%$ and AUC to
$87.5\pm2.3\%$. Relative to the full model, this corresponds to an
approximately 5.7-point ACC reduction using the unrounded fold means,
supporting the importance of learning kernel relevance rather than merely
expanding the candidate kernel set.

\begin{figure}[t]
\centering
\includegraphics[width=\columnwidth]{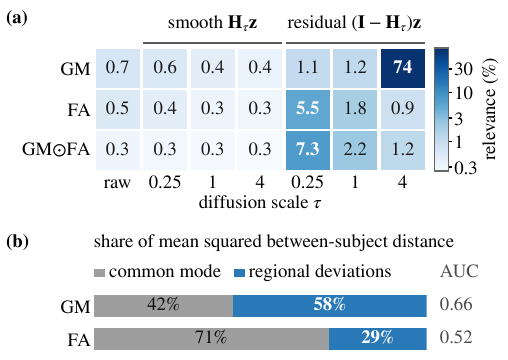}
\caption{(a) Mean relative kernel relevance $w_q$ of \method\ over five
outer folds (\%, log color scale); the GM residual at $\tau=4$ receives
68--80\% across folds. (b) Post-hoc descriptive decomposition of mean
squared between-subject distance into the subject-level common mode
(regional mean of standardized values) and regional deviations over all
$N=244$ subjects; values at right show the AUC of the common-mode score.}
\label{fig:weights}
\end{figure}

\subsection{Kernel Relevance and Spectral Interpretation}

Fig.~\ref{fig:weights}a shows the relative kernel relevances learned across
the five outer folds. The GM residual at $\tau=4$ dominates consistently,
receiving 74\% mean relevance and 68--80\% across individual folds. The
next-largest contributions are the $\tau=0.25$ GM$\odot$FA residual
product kernel (7.3\%) and FA residual kernel (5.5\%), whereas each raw
or smooth kernel receives less than 1\% on average. The relevance
distribution has $N_{\mathrm{eff}}=3.2$ (2.6--3.9 across folds),
indicating strong concentration over a small subset of the 21 candidate
kernels. By comparison, when only the two raw GM and FA kernels are
available, approximately 90\% of the relative relevance is assigned to
raw GM. The multiscale decomposition therefore exposes representations unavailable to the raw-kernel model.

To examine why the coarse GM residual is emphasized, Fig.~\ref{fig:weights}b
provides a post-hoc descriptive analysis over all 244 subjects. This post-hoc analysis was not used for training, kernel selection, or hyperparameter tuning. The
subject-wise mean of the standardized regional values is almost perfectly
aligned with the first principal component ($r=0.998$) and accounts for
42\% of the mean squared between-subject distance in GM and 71\% in FA.
However, this common-mode score is only moderately discriminative for GM
(AUC 0.66) and near chance for FA (AUC 0.52); for GM it also correlates
with age ($r=-0.40$). Because RBF similarity depends on aggregate
between-subject distances, such high-variance broad variation can strongly
influence raw-feature similarity despite carrying limited diagnostic
information. The residual $(\mathbf{I}-\mathbf{H}_{\tau})\mathbf{z}$
attenuates low graph-frequency variation, so the strong relevance of the
$\tau=4$ GM residual is consistent with emphasizing regional deviations
after suppressing broad subject-level variation. This analysis provides
an interpretation of the learned relevance pattern rather than evidence
that anatomical adjacency itself is uniquely responsible for the observed
performance.

% ---------------------------------------------------------------------------
\section{Conclusion}
\label{sec:conclusion}
We introduced \method, a data-efficient framework that represents regional
GM and FA on a shared atlas graph, decomposes them into multiscale
graph-spectral representations, and learns the relative relevance of the
resulting unimodal and cross-modal kernels through regularized GP evidence.
On OASIS-3 ($N=244$), \method\ achieved the highest mean ACC
($82.4\%$) and AUC ($0.891$) among the evaluated methods. Ablations showed that the graph-spectral
representations improve classification accuracy and that evidence-based
kernel weighting is important, outperforming uniform averaging of the same
21 kernels by approximately 5.7 percentage points in ACC. The learned relevance
consistently concentrated on the coarse-scale GM residual, while the
post-hoc analysis suggests that this representation attenuates broad,
high-variance subject-level variation and emphasizes regional patterns.
Future work will evaluate \method\ on independent cohorts, account explicitly
for acquisition and preprocessing nuisance effects, and further disentangle
the contribution of anatomical graph structure from generic common-mode
suppression, including through connectome-derived graphs and additional
diffusion measures.

% \vfill\pagebreak

% ---------------------------------------------------------------------------
% \section{Compliance with ethical standards}
% \label{sec:ethics}
% This research study was conducted retrospectively using de-iden\-ti\-fied human subject data made available in open access by OASIS-3~\cite{lamontagne2019oasis3}. The data were used in accordance with the OASIS data use terms accepted at download. Ethical review and approval were not required for this study in accordance with local legislation and institutional requirements, as the research involved secondary analysis of existing, publicly available, fully de-identified data.

% \section{Acknowledgments}
% \label{sec:ack}
% This work was supported by Monash eResearch capabilities, including High Performance Computing (HPC). The authors also acknowledge the Monash University Malaysia High Performance Computing for the provision of computational resources. Data were provided by OASIS-3: Longitudinal Multimodal Neuroimaging; Principal Investigators: T.~Benzinger, D.~Marcus, J.~Morris; NIH P30~AG066444, P50~AG00561, P30~NS09857781, P01~AG026276, P01~AG003991, R01~AG043434, UL1~TR000448, R01~EB009352. The authors received no specific funding for this work.

\bibliographystyle{IEEEbib}
% \small
\bibliography{strings,refs}

\end{document}